\documentclass[11pt,reqno]{amsart}
\usepackage[T1]{fontenc}
\usepackage{lmodern,amssymb,booktabs,tikz,needspace}
\usepackage[expansion=false]{microtype}
\usetikzlibrary{arrows.meta}
\usepackage[letterpaper,textwidth=434pt,textheight=650pt,headsep=16pt,centering]{geometry}
\definecolor{ink}{HTML}{142D42}
\definecolor{sea}{HTML}{006D70}
\definecolor{rust}{HTML}{994319}
\definecolor{mist}{HTML}{DDF1EE}
\definecolor{sand}{HTML}{FDE6CD}
\definecolor{slate}{HTML}{526677}
\definecolor{cloud}{HTML}{F1F4F6}
\usepackage[colorlinks=true,linkcolor=sea,citecolor=sea,urlcolor=sea,
  pdftitle={A Toda bracket for three-dimensional quantum cellular automata},
  pdfauthor={Bowen Yang}]{hyperref}

\newcommand{\A}{\mathcal A}
\newcommand{\B}{\mathcal B}
\newcommand{\D}{\mathcal D}
\newcommand{\Q}{\mathbb Q}
\newcommand{\Z}{\mathbb Z}
\newcommand{\C}{\mathbb C}
\newcommand{\Sph}{\mathbb S}
\newcommand{\Qspace}{\mathcal Q}
\newcommand{\Qspec}{\mathbf{QCA}}
\newcommand{\id}{\mathrm{id}}
\newcommand{\ind}{\operatorname{ind}}
\newcommand{\Br}{\operatorname{Br}}
\newcommand{\Hom}{\operatorname{Hom}}
\newcommand{\pos}{\Q_{>0}^{\times}}
\newcommand{\toda}[1]{\langle 2,\eta,#1\rangle}
\newcommand{\arxiv}[1]{\href{https://arxiv.org/abs/#1}{arXiv:#1}}
\newcommand{\topic}[1]{\par\medskip\noindent\emph{#1.}\enspace\ignorespaces}
\newtheorem{result}{Theorem}

\newtheorem{lemma}{Lemma}[section]
\newtheorem{prop}[lemma]{Proposition}
\newtheorem*{mainthm}{Main Theorem}
\theoremstyle{remark}
\newtheorem*{remark}{Remark}
\title[A Toda bracket for three-dimensional QCA]{A Toda bracket for three-dimensional\\ quantum cellular automata}
\author{Bowen Yang}
\address{Harvard University}
\email{bowen\_yang@g.harvard.edu}
\date{}
\begin{document}
\begin{abstract}
What information about quantum cellular automata (QCA) lies beyond
their classification groups? We exhibit a nonzero Toda bracket
linking three-dimensional QCA to the one-dimensional index.
Consequently, the QCA spectrum does not split as a product of
shifted Eilenberg--Mac Lane spectra. The proof rests on a dictionary,
valid in every dimension, between the homotopy of the QCA spaces and
QCA themselves. Loops correspond to QCA, fillings of loops to
truncations of circuits, and two-spheres to QCA supported near a
hyperplane. This dictionary is of independent interest.
\end{abstract}
\maketitle

\section{Introduction}\label{sec:intro}
\subsection{Beyond the classification groups}\label{sec:groups}

Is there more to quantum cellular automata (QCA) than their
classification groups, even if we know these groups in every dimension?

We answer this affirmatively. The QCA groups in dimensions three and
one are tied together by a Toda bracket, which the groups alone
cannot see. Section~\ref{sec:intro} explains the question, the answer
and why it holds, and it is written to be read on its own.
Section~\ref{sec:proofs} contains complete proofs.

A QCA updates a lattice of quantum spins in one time step. The
update is reversible, and information travels at most a fixed
distance. For example, on a chain of identical spins we can shift
every spin one site to the right.

More precisely, let $\A=\bigotimes_{z\in\Z^d}\operatorname{Mat}_{q_z}(\C)$
be the \emph{full spin algebra} of local observables. The tensor
product is algebraic, with identities outside a finite set. The
\emph{support} of an observable is the smallest set of sites outside
which it is the identity. The spin dimensions $q_z$ are finite but need not be uniformly bounded.
We allow $q_z=1$, so that a spin system on a region extends to $\Z^d$
by sites of dimension one.
A QCA is a $*$-automorphism $\alpha$ of $\A$ such that both $\alpha$
and $\alpha^{-1}$ enlarge supports by at most a fixed distance.

A \emph{circuit} is a QCA built from finitely many layers of local
unitary gates. Within each layer the gates have disjoint supports
of uniformly bounded diameter. We \emph{stack} two QCA by running
them in parallel on the tensor product of the spins at each site.
Stacking with the identity, which adds spins that the QCA leaves
unchanged, is called \emph{stabilization}. Write $G_d$ for the
group of $d$-dimensional QCA up to circuits and stabilization, with
stacking as the group law. A QCA is \emph{nontrivial} if it is
nonzero in $G_d$, that is, if no stabilization of it is a circuit.

In low dimensions these groups are known. The
Gross--Nesme--Vogts--Werner (GNVW) index~\cite{GNVW} measures the
flow of quantum information across a cut. It identifies $G_1$ with
the multiplicative group $\pos$ of positive rationals. For example,
a shift of a qubit chain has index $2$ in one direction and $1/2$
in the other. In two dimensions $G_2=0$~\cite{FH,Haah}. Three
dimensions are the subject of recent work, to which we return in
Section~\ref{sec:halfplane}.

Each group $G_d$ describes one dimension in isolation. Yet QCA of
different dimensions interact. A QCA in $d-1$ dimensions can act on
a hyperplane in $\Z^d$, and a QCA in $d$ dimensions leaves a
$(d-1)$-dimensional trace on a boundary. Do such interactions tie
the groups together in ways that the groups alone cannot express?
To ask this, we need a single object that holds all dimensions at
once.

\subsection{The QCA spectrum}\label{sec:spectrum}

Ji and the author \cite{JY} constructed spaces
$\Qspace_0,\Qspace_1,\Qspace_2,\dots$ satisfying
\begin{equation}\label{eq:deloop}
    \pi_0\Qspace_d=G_d,\qquad \Qspace_d\simeq\Omega\Qspace_{d+1},
\end{equation}
where $\Omega$ denotes the based loop space. Iterating gives
$\pi_k\Qspace_d=G_{d-k}$ for $0\leq k\leq d$. For $d=3$:
\par\medskip
{\centering\renewcommand{\arraystretch}{1.13}
\begin{tabular*}{.89\linewidth}{@{\extracolsep{\fill}}lll@{}}
\toprule
In $\Qspace_3$ & Homotopy group & QCA classification\\
\midrule
Components & $\pi_0\Qspace_3=G_3$ & Three dimensions\\
Based loops & $\pi_1\Qspace_3=G_2=0$ & Two dimensions\\
Based two-spheres & $\pi_2\Qspace_3=G_1\cong\pos$ & One dimension\\
\bottomrule
\end{tabular*}\par}
\medskip

A sequence of spaces, each equivalent to the loop space of the next,
is a \emph{spectrum}, more precisely an $\Omega$-spectrum
(Section~\ref{sec:primer}). The spaces $\Qspace_d$ thus form the
\emph{QCA spectrum} $\Qspec$. Its homotopy group in degree $-d$ is
$\pi_0\Qspace_d$, so the QCA groups appear in nonpositive degrees:
\[
   \pi_{-d}\Qspec=G_d\qquad(d\geq0).
\]
The QCA spectrum is not an artificial device. We give two reasons.

\topic{The construction is natural}
Each space $\Qspace_d$ is built from the most basic data available,
namely spin systems on $\Z^d$, the QCA between them, and stacking. These are
fed into Segal's group completion machine~\cite{Segal}, which also
produces algebraic $K$-theory from the projective modules over a
ring. Nothing is put in by hand. The group $G_d$ comes out as a
homotopy group. Group completion abelianizes the group of stabilized
QCA, and its commutators are exactly the stabilized
circuits~\cite{JY}. This is the analogue of Whitehead's
lemma~\cite{Weibel}, which says that the commutator subgroup of the
stable general linear group is generated by elementary matrices. The deloopings come from cutting the lattice
along a hyperplane.

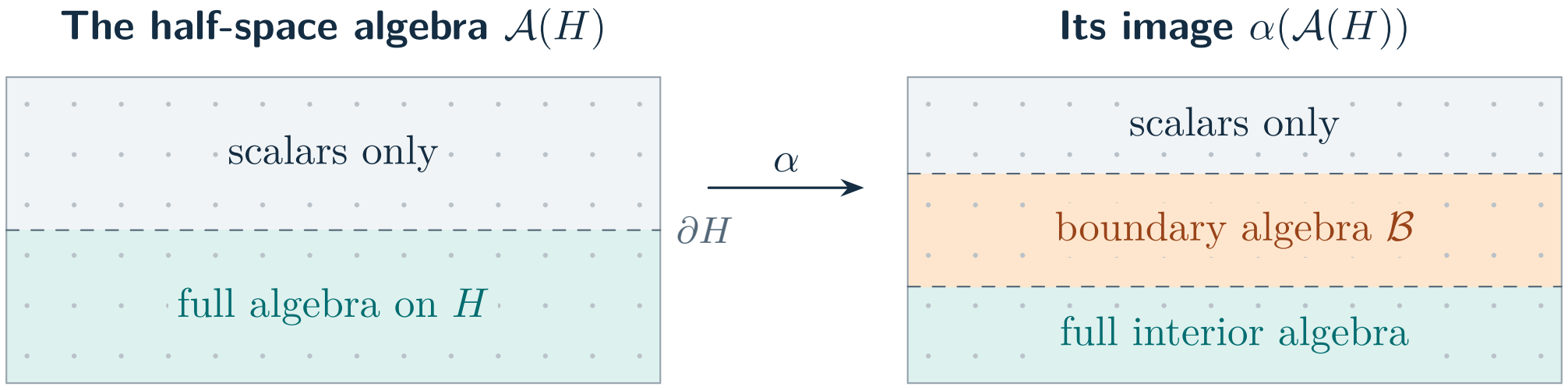
\begin{figure}[!ht]
\centering
\begin{tikzpicture}[x=1cm,y=1cm,draw=ink,text=ink,>=Stealth,
    font=\small, line cap=round]
\node[font=\sffamily\bfseries\small] at (2.775,1.71) {The half-space algebra $\A(H)$};
\node[font=\sffamily\bfseries\small] at (10.425,1.71) {Its image $\alpha(\A(H))$};
\foreach \x in {0,7.65}{
 \begin{scope}[xshift=\x cm]
  \fill[cloud] (0,-1.30)rectangle(5.55,1.30);
  \ifdim \x pt=0pt
    \fill[mist] (0,-1.30) rectangle(5.55,0);
  \else
    \fill[mist] (0,-1.30)rectangle(5.55,-.48);
    \fill[sand] (0,-.48)rectangle(5.55,.48);
  \fi
  \foreach \i in {0,...,13}\foreach \j in {0,...,5}
     \fill[slate!40] (.175+.4*\i,-1.07+.428*\j) circle(.59pt);
  \draw[slate!60,thin](0,-1.30)rectangle(5.55,1.30);
 \end{scope}}
\draw[slate,dashed] (0,0)--(5.55,0) node[right,font=\footnotesize] {$\partial H$};
\node[fill=mist,inner sep=2pt,text=sea] at (2.775,-.65) {full algebra on $H$};
\node[fill=cloud,inner sep=2pt] at (2.775,.65) {scalars only};
\draw[->,semithick] (5.96,.36)--(7.28,.36) node[midway,above] {$\alpha$};
\draw[slate,dashed](7.65,.48)--(13.2,.48) (7.65,-.48)--(13.2,-.48);
\node[fill=mist,inner sep=1.5pt,text=sea] at (10.425,-.89) {full interior algebra};
\node[fill=sand,inner sep=2pt,text=rust] at (10.425,0) {boundary algebra $\B$};
\node[fill=cloud,inner sep=1.5pt] at (10.425,.89) {scalars only};
\end{tikzpicture}
\caption{A cross-section of the half-space and its image. In the
slab, the boundary algebra $\B$ may be a proper subalgebra of the
full spin algebra.}
\label{fig:boundary}
\end{figure}

The clearest sign of naturality is that the spectrum contains a
theorem found independently of it, Haah's
correspondence~\cite{Haah}. It works in every dimension $d\geq1$. We describe
it for three-dimensional QCA, the case we need, since its boundary
algebra reappears in the Main Theorem. Cut $\Z^3$ along a plane and apply a
QCA $\alpha$ to the algebra $\A(H)$ of the lower half-space $H$. The
image contains every observable supported deep inside $H$, and it is
supported in a fixed enlargement of $H$. Splitting off the full spin
algebra of the interior leaves Haah's boundary algebra
$\B=\partial\alpha$ in a slab
of bounded thickness (Figure~\ref{fig:boundary}). Grouping sites
across the thickness of the slab gives a system on a plane.

The algebra $\B$ is an \emph{invertible subalgebra}. This means that
multiplication gives a local isomorphism, with local inverse,
\begin{equation}\label{eq:factor}
   \B\otimes\D \xrightarrow{\ \cong\ }\A_{\rm slab},
   \qquad b\otimes e\longmapsto be,
\end{equation}
where $\D$ is the commutant of $\B$ in $\A_{\rm slab}$. Two
invertible subalgebras are \emph{stably locally isomorphic} if they
become locally isomorphic after stacking each with a full spin
algebra. Their stable classes form the planar Brauer group $\Br_2$
under stacking, and~\eqref{eq:factor} says that $[\D]=-[\B]$.
Defining $\Br_d$ in the same way in each dimension, Haah proved that
$[\alpha]\mapsto[\partial\alpha]$ is an isomorphism
$G_{d+1}\cong\Br_d$ for every $d\geq1$~\cite{Haah}. We use the case
$G_3\cong\Br_2$. (Haah works with blending
modulo shifts; for stabilized circuits see~\cite{JY}.)

The spectrum categorifies this correspondence. Take planar
invertible subalgebras as objects and local $*$-isomorphisms as
arrows. Stacking makes this groupoid symmetric monoidal, and group
completion gives a model of the space $\Qspace_3$, and indeed of the
shifted spectrum $\Sigma^3\Qspec$ (Section~\ref{sec:primer}) in
nonnegative degrees~\cite{JY}. In this model a full spin algebra
lies in the base point component, a planar QCA is an arrow from it to
itself, hence a loop in $\Qspace_3$, and on path components we recover
Haah's correspondence $G_3\cong\Br_2$ (Section~\ref{subsec:model}).

\topic{It sees anomalies}
Recall that the classifying space of a groupoid has a vertex for each
object, an edge for each arrow, and a triangle with edges $f$, $g$
and $gf$ for each composable pair of arrows other than identities.
The edge of an identity arrow is collapsed to its vertex. A finite group $G$ acting by
$d$-dimensional QCA, $d\geq1$, gives a based map
$BG\to\Qspace_{d+1}$. Each group element acts by a QCA, hence gives a
point of $\Qspace_d\simeq\Omega\Qspace_{d+1}$, that is, a loop in
$\Qspace_{d+1}$, and each relation $g\cdot h=gh$ fills a triangle.
The groups see only the induced homomorphism
$G\to\pi_1\Qspace_{d+1}=G_d$, which classifies the elements one at a
time. Even when each element acts by a circuit, the loops may not
contract compatibly with the group law. Then the action has no
on-site linear realization, in which $G$ acts through a linear
representation on each site separately. Such obstructions are
lattice anomalies. In a second paper Ji and the
author~\cite{JYanom} recovered
low-degree lattice anomalies~\cite{TLE,KS,KX} from the homotopy class
of the full action,
\[
   [BG\to\Qspace_{d+1}]\in[BG,\Qspace_{d+1}]_*
      =\widetilde{\Qspec}^{d+1}(BG),
\]
a cohomology class of $BG$ with coefficients in $\Qspec$
(Section~\ref{sec:primer}). See also Czajka, Geiko and
Thorngren~\cite{CGT} on blend anomalies.

\subsection{Spectra are more than their homotopy groups}\label{sec:primer}

Anomalies show that maps into $\Qspec$ carry more information than
the groups $G_d$. Our opening question asks whether $\Qspec$ itself
does. To make it precise, we need a little more about spectra.

\topic{Spectra}
A \emph{spectrum} $E$ is a sequence of based spaces
$E_0,E_1,E_2,\dots$ with structure maps $\Sigma E_n\to E_{n+1}$, or
equivalently their adjoints $E_n\to\Omega E_{n+1}$. Its homotopy
groups $\pi_kE=\operatorname{colim}_n\pi_{k+n}E_n$ may be nonzero in
negative degrees. A map of spectra is a sequence of maps compatible
with the structure maps. For every integer $m$, the shift
$\Sigma^mE$ has $n$th space $E_{n+m}$, read as a point when $n+m<0$.
It moves every homotopy group up by $m$ degrees, so
$\pi_k\Sigma^mE=\pi_{k-m}E$. Looping each space, $(\Omega E)_n=\Omega
E_n$, also moves every homotopy group down by one degree, and
$\Omega E\simeq\Sigma^{-1}E$. We use this to identify $\Omega$ with
$\Sigma^{-1}$ on spectra.

We call $E$ an \emph{$\Omega$-spectrum} if the adjoint structure maps
are equivalences, $E_n\simeq\Omega E_{n+1}$. Then the colimit is
already attained at each $n\geq -k$, so $\pi_kE=\pi_{k+n}E_n$. Thus
points, based loops and based two-spheres in $E_0$ represent elements
of $\pi_0E$, $\pi_1E$ and $\pi_2E$, and $E$ defines a cohomology
theory on based spaces by $\widetilde E^n(Y)=[Y,E_n]_*$. Every
spectrum is equivalent to an $\Omega$-spectrum, and whenever we speak
of the spaces $E_n$ we use such a model.

\topic{Three examples}
\begin{itemize}
\item The \emph{Eilenberg--Mac Lane spectrum} $HM$ of an abelian
group $M$ has $n$th space $K(M,n)$, since $\Omega K(M,n+1)\simeq K(M,n)$.
Its only homotopy group is $M$, in degree zero, and it represents
ordinary cohomology with coefficients in $M$.
\item The \emph{sphere spectrum} $\Sph$ has $n$th space $S^n$, with the
identifications $\Sigma S^n=S^{n+1}$ as structure maps. It is not an
$\Omega$-spectrum; an $\Omega$-spectrum model has $n$th space
$\operatorname{colim}_j\Omega^jS^{n+j}$. Its homotopy groups
$\operatorname{colim}_n\pi_{k+n}S^n$ are the stable homotopy groups
of spheres. We need $\pi_0\Sph=\Z$, $\pi_1\Sph=\Z/2$, and
$\pi_2\Sph=\Z/2$~\cite{Toda}. The group $\pi_1\Sph$ is generated by
the stable Hopf map $\eta$, represented by the suspensions
$S^{n+3}\to S^{n+2}$ of the Hopf map $S^3\to S^2$, and $\pi_2\Sph$ is
generated by $\eta^2$.
Homotopy classes of maps $\Sigma^k\Sph\to E$ correspond to elements
of $\pi_kE$.
\item Given abelian groups $M_k$, the product
$\prod_k\Sigma^kHM_k$ has $M_k$ in degree $k$. It is the simplest
spectrum with prescribed homotopy groups. We call a spectrum
\emph{split} if it is equivalent to such a product.
\end{itemize}

\topic{Homotopy groups are not enough}
Every spectrum $E$ has the same homotopy groups as the split
spectrum $\prod_k\Sigma^kH\pi_kE$, so the groups alone cannot tell
whether $E$ splits. What they miss is how the groups interact.
Viewing $x\in\pi_kE$ as a map $\Sigma^k\Sph\to E$, composition with
$\eta$ gives $x\eta\in\pi_{k+1}E$. In a split spectrum $x\eta=0$,
since $x$ lies in the factor $\Sigma^kH\pi_kE$, which has nothing in
degree $k+1$. In $\Sph$, by contrast, $1\cdot\eta=\eta$ is nonzero,
so $\Sph$ is not split. More systematically, every spectrum is
assembled from the pieces $\Sigma^kH\pi_kE$ by its Postnikov tower.
The gluing data are called \emph{$k$-invariants}, and the spectrum
splits exactly when they all vanish.

\topic{The Toda bracket}
Sometimes $x\eta$ vanishes for a trivial reason, for instance
because $\pi_{k+1}E=0$. A subtler invariant, the Toda
bracket~\cite{Toda}, can then still detect that $E$ is not split. It
compares two ways of filling one loop by a disk, so we begin with
fillings.

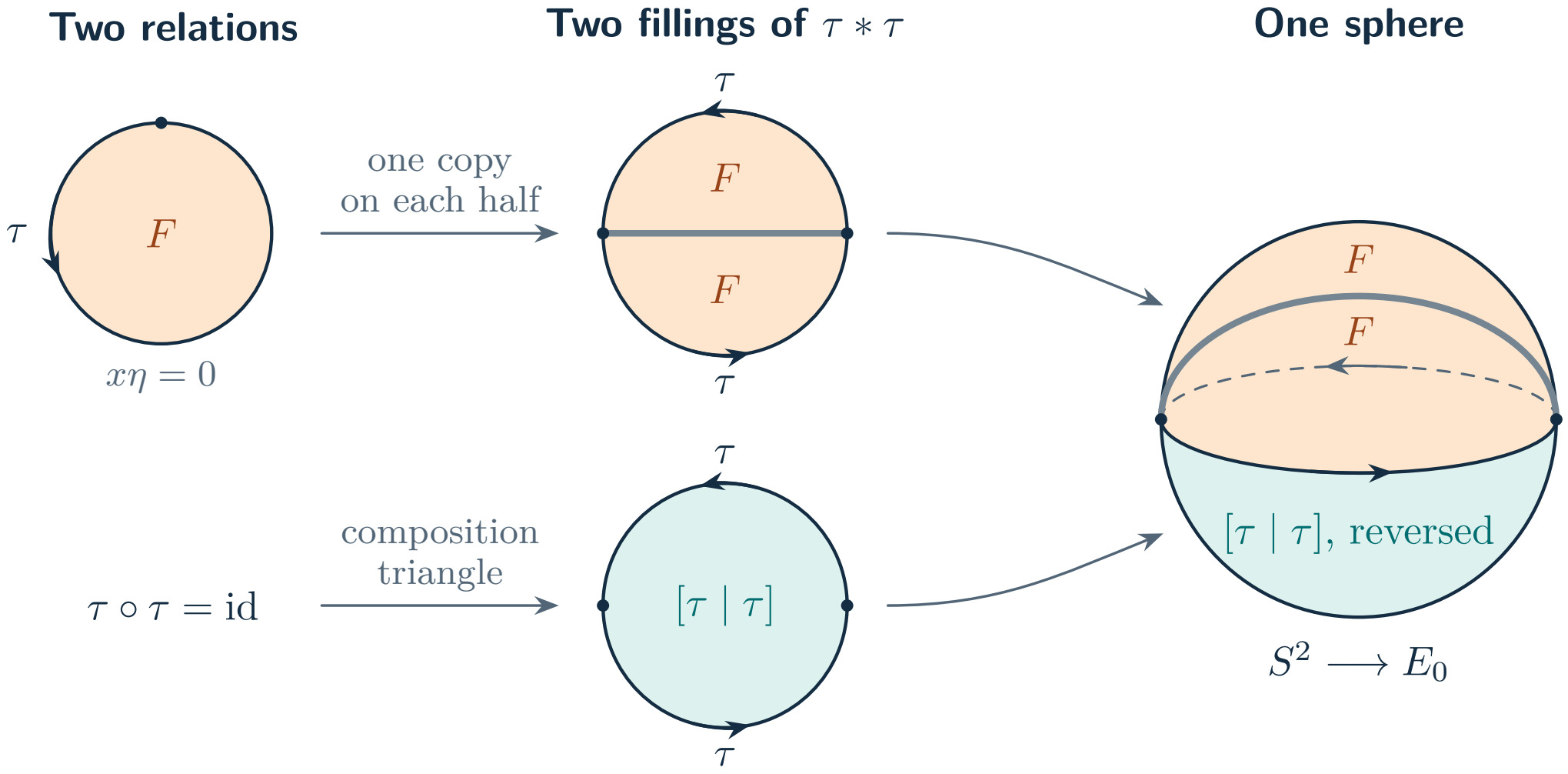
\begin{figure}[!ht]
\centering
\begin{tikzpicture}[x=1cm,y=1cm,text=ink,draw=ink,font=\small,
   line cap=round,line join=round,
   >={Stealth[length=2.1mm,width=1.6mm]},
   heading/.style={font=\sffamily\bfseries\small},
   rim/.style={line width=.82pt},
   fixed/.style={draw=slate!80,line width=1.6pt},
   nextpic/.style={->,line width=.65pt,draw=slate},
   note/.style={font=\footnotesize,text=slate,align=center}]
\node[heading] at (0.1,3.38) {Two relations};
\node[heading] at (4.85,3.38) {Two fillings of $\tau*\tau$};
\node[heading] at (10.3,3.38) {One sphere};
\fill[sand] (0,1.6) circle(.95);
\draw[rim] (0,1.6) circle(.95);
\draw[rim,->] (0,1.6) ++(160:.95) arc[start angle=160,end angle=203,radius=.95];
\fill[ink] (0,2.55) circle(1.5pt);
\node at (-1.24,1.6) {$\tau$};
\node[text=rust] at (0,1.6) {$F$};
\node[note] at (0,.36) {$x\eta=0$};
\draw[nextpic] (1.38,1.6)--(3.42,1.6);
\node[note] at (2.4,2.03) {one copy\\[-1pt]on each half};
\fill[sand] (4.85,1.6) circle(1.05);
\draw[fixed] (3.8,1.6)--(5.9,1.6);
\draw[rim] (4.85,1.6) circle(1.05);
\node[text=rust] at (4.85,2.08) {$F$};
\node[text=rust] at (4.85,1.12) {$F$};
\node at (0.1,-1.6) {$\tau\circ\tau=\id$};
\draw[nextpic] (1.38,-1.6)--(3.42,-1.6);
\node[note] at (2.4,-1.17) {composition\\[-1pt]triangle};
\fill[mist] (4.85,-1.6) circle(1.05);
\draw[rim] (4.85,-1.6) circle(1.05);
\node[text=sea] at (4.85,-1.6) {$[\tau\mid\tau]$};
\foreach \yc in {1.6,-1.6}{
  \begin{scope}[shift={(4.85,\yc)}]
    \draw[rim,->] (75:1.05) arc[start angle=75,end angle=102,radius=1.05];
    \draw[rim,->] (255:1.05) arc[start angle=255,end angle=282,radius=1.05];
    \fill[ink] (-1.05,0) circle(1.5pt) (1.05,0) circle(1.5pt);
    \node at (0,1.3) {$\tau$};
    \node at (0,-1.3) {$\tau$};
  \end{scope}}
\draw[nextpic] (6.25,1.6) to[out=0,in=158] (8.62,.98);
\draw[nextpic] (6.25,-1.6) to[out=0,in=202] (8.62,-.98);
\begin{scope}[xshift=10.3cm]
  \fill[mist] (0,0) circle(1.7);
  \fill[sand] (1.7,0) arc(0:180:1.7) arc(180:360:1.7 and .46);
  \draw[rim] (0,0) circle(1.7);
  \draw[slate,dashed,semithick] (1.7,0) arc(0:180:1.7 and .46);
  \draw[slate,semithick,->] (76:1.7 and .46) arc(76:100:1.7 and .46);
  \draw[rim] (-1.7,0) arc(180:360:1.7 and .46);
  \draw[rim,->] (256:1.7 and .46) arc(256:280:1.7 and .46);
  \draw[fixed] (1.7,0) arc(0:180:1.7 and 1.06);
  \fill[ink] (-1.7,0) circle(1.5pt) (1.7,0) circle(1.5pt);
  \node[text=rust] at (0,1.38) {$F$};
  \node[text=rust] at (0,.76) {$F$};
  \node[text=sea] at (0,-.98) {$[\tau\mid\tau]$, reversed};
  \node at (0,-2.08) {$S^2\longrightarrow E_0$};
\end{scope}
\end{tikzpicture}
\caption{Two fillings of the same loop glue into a sphere that
measures their difference. For the Toda bracket $\toda{x}$ the loop
is $\tau*\tau$. The drawings are domains of maps into $E_0$. In our
application $E=\Sigma^3\Qspec$, so $E_0$ is the space $\Qspace_3$. Each edge or arc labelled $\tau$
traces the loop $\tau$ once, in the direction of its arrow. Dots and
thick grey segments go to the base point $*$. In the top row, the
filling $F$ is used once on each half of a disk. In the bottom row,
the composition triangle $[\tau\mid\tau]$ is a disk bounded by
$\tau*\tau$, since its identity edge is collapsed to the base point. On the
sphere, the thick arc is the diameter of the top disk, and the dashed
arc is the back half of the equator.}
\label{fig:fillings}
\end{figure}

Let $\beta$ be a loop at the base point $*$ of a space $Y$. A
\emph{filling} of $\beta$ is a map $D^2\to Y$ whose restriction to
the boundary circle traces $\beta$. A filling amounts to a based
nullhomotopy of $\beta$, so fillings exist exactly when $\beta$ is
null in $\pi_1Y$. Two fillings $F_1$ and $F_2$ of $\beta$ glue to a
map $S^2\to Y$. Put $F_1$ on the northern hemisphere and $F_2$ on the
southern one, so that both trace $\beta$ along the equator, as on the
right of Figure~\ref{fig:fillings}. The two hemispheres induce
opposite orientations on the equator, so $F_2$ enters with its
orientation reversed. The class of this sphere in $\pi_2Y$ measures
the difference of the two fillings. It vanishes exactly when $F_1$
deforms to $F_2$ with the boundary held fixed, and changing $F_1$ by
a sphere $b\in\pi_2Y$ changes it by $b$.

\topic{A model of $\eta$}
By the Barratt--Priddy--Quillen theorem~\cite{BP,Segal}, group
completing the groupoid of finite sets under disjoint union produces
$\Sph$, with a one-element set representing $1\in\pi_0\Sph$. In the
classifying space, the transposition $\tau$ of a two-element set is a
loop, and it represents $\eta$. Since $\tau\circ\tau=\id$, the composition
triangle $[\tau\mid\tau]$ has edges $\tau$, $\tau$ and $\id$, and the
identity edge is collapsed to its vertex. So $[\tau\mid\tau]$ is a
disk whose boundary is the loop $\tau*\tau$ that runs around $\tau$
twice. It is a filling of $\tau*\tau$, and it exhibits the relation
$2\eta=0$.

Now let $x\in\pi_0E$, viewed as a map $x\colon\Sph\to E$. Suppose
that $E$ comes from a symmetric monoidal groupoid, as $\Sigma^3\Qspec$
does in nonnegative degrees (Section~\ref{sec:spectrum}), and
that $x$ is the class of an object $\B$. Then $x$ sends a finite set
$J$ to the sum of $|J|$ copies of $\B$, and a bijection to the
corresponding permutation of the summands. The transposition goes to
the loop that exchanges two copies of $\B$, moved to the base
point $*$ of $E_0$. This loop represents $x\eta$. Since the exchange
squares to the identity, $x$ also carries $[\tau\mid\tau]$ to a filling
of the image of $\tau*\tau$. We keep writing $\tau$ and $[\tau\mid\tau]$
for these images in $E_0$.

\topic{Two fillings of $\tau*\tau$}
Suppose now that $x\eta=0$. Then $\tau$ has a filling
$F\colon D^2\to E_0$, and $\tau*\tau$ has two fillings
(Figure~\ref{fig:fillings}). The first, in the top row, uses two copies
of $F$. Draw a diameter in a disk and send it to $*$. Crushing the
diameter to a point turns the disk into two disks that touch at one
point, and we map each of them by $F$. Going around the boundary, we
meet $\tau$ twice. This is the same pinch that is used to add elements
of homotopy groups. The second filling is $[\tau\mid\tau]$, in the
bottom row.
Gluing the two fillings, with the two copies of $F$ on the northern
hemisphere and $[\tau\mid\tau]$, reversed, on the southern one, gives a sphere
$S^2\to E_0$.

This sphere depends on the choice of $F$. Changing $F$ by a sphere
$b\in\pi_2E$ changes each copy of $F$ by $b$, in the same direction,
so the glued sphere changes by $b+b=2b$. The disk $[\tau\mid\tau]$ comes from
$\Sph$, where two fillings of $\tau*\tau$ differ by an element of
$\pi_2\Sph=\{0,\eta^2\}$. So it can change only by
$x\eta^2=(x\eta)\eta=0$. The glued sphere therefore gives a
well-defined class, the \emph{Toda bracket}
\[
   \toda{x}\in\pi_2E/2\pi_2E .
\]
The notation lists the maps $2$, $\eta$ and $x$ in the order in which
they are applied. The relation $2\eta=0$ supplies $[\tau\mid\tau]$, and
$x\eta=0$ supplies $F$.
For $x\in\pi_kE$ with $x\eta=0$ we apply the same construction to
$\Sigma^{-k}E$, in which $x$ lies in degree zero, and obtain a class in
$\pi_{k+2}E/2\pi_{k+2}E$.\footnote{This is an instance of Toda's
general construction~\cite{Toda,Schwede}. For maps
$W\xrightarrow{f}U\xrightarrow{g}V\xrightarrow{h}Y$ with
$gf\simeq0$ and $hg\simeq0$, the two resulting nullhomotopies of
$hgf$ glue to maps $\Sigma W\to Y$. Here $f=2$, $g=\eta$ and $h=x$.}

\topic{Split spectra have trivial brackets}
If $E$ is split, then $\toda{x}=0$ for every $x\in\pi_0E$. Indeed,
$x$ factors through $H\pi_0E$, whose homotopy groups
vanish in degrees one and two. Both fillings can be chosen there,
and the sphere they form is null. A nonzero Toda bracket therefore
proves that a spectrum is not split, even when every product with
$\eta$ vanishes.

\subsection{Is the QCA spectrum split?}\label{sec:question}

We can now state our opening question precisely. Is the QCA
spectrum determined by its homotopy groups, that is, is
\[
   \Qspec\ \simeq\ \prod_k\Sigma^kH\pi_k\Qspec\ ?
\]

\begin{remark}
A nontrivial anomaly does not rule out a splitting. If $\Qspec$ were
split, the anomaly group $\widetilde{\Qspec}^{d+1}(BG)$ would be the
product of the ordinary cohomology groups
$\widetilde H^{d+1+k}(BG;\pi_k\Qspec)$, and these are often nonzero.
A nonzero anomaly says that one particular map $BG\to\Qspace_{d+1}$ is
not null. Whether $\Qspec$ splits is a question about the spectrum
itself.
\end{remark}

\begin{figure}[!ht]
\centering
\begin{tikzpicture}[x=1cm,y=1cm,draw=ink,text=ink,font=\small,
    line cap=round,>={Stealth[length=2.0mm,width=1.5mm]},
    heading/.style={font=\sffamily\bfseries\small},
    grp/.style={circle,fill=sea,inner sep=0pt,minimum size=5.5pt},
    nil/.style={circle,draw=slate,fill=white,semithick,inner sep=0pt,
       minimum size=5.5pt},
    eta/.style={sea,line width=1.1pt}]
\foreach \ox/\title in {0/{A split spectrum},
    4.75/{The sphere spectrum $\Sph$},9.5/{The QCA spectrum $\Sigma^3\Qspec$}}{
  \node[heading] at (\ox+1.25,1.55) {\title};
  \draw[slate!50] (\ox-.35,0)--(\ox+2.85,0);
  \foreach \k in {0,1,2}
    \node[font=\scriptsize,text=slate] at (\ox+1.25*\k,-.92) {degree \k};}
\foreach \k/\lab in {0/{$M_0$},1/{$M_1$},2/{$M_2$}}{
  \node[grp] at (1.25*\k,0) {};
  \node[below=3pt] at (1.25*\k,0) {\lab};}
\foreach \k/\lab in {0/{$\Z$},1/{$\Z/2$},2/{$\Z/2$}}{
  \node[grp] at (4.75+1.25*\k,0) {};
  \node[below=3pt] at (4.75+1.25*\k,0) {\lab};}
\draw[eta] (4.8,.1) to[bend left=55] node[above=-1pt]{$\eta$} (5.95,.1);
\draw[eta] (6.05,.1) to[bend left=55] node[above=-1pt]{$\eta$} (7.2,.1);
\node[grp] at (9.5,0) {};
\node[below=3pt] at (9.5,0) {$G_3$};
\node[nil] at (10.75,0) {};
\node[below=3pt] at (10.75,0) {$G_2=0$};
\node[grp] at (12,0) {};
\node[below=3pt] at (12,0) {$G_1$};
\draw[slate!80,densely dotted,line width=.9pt]
   (9.55,.1) to[bend left=55] (10.69,.11);
\draw[rust,dashed,line width=1.1pt,->]
   (9.52,.13) to[bend left=64] node[above=-1pt]{$\toda{-}$} (11.96,.13);
\end{tikzpicture}
\caption{Homotopy groups in degrees $0$, $1$ and $2$, with arcs
showing how they interact. Solid arcs are multiplication by $\eta$.
A split spectrum has no arcs. In $\Sph$, the map $\eta$ links all
three degrees. In $\Sigma^3\Qspec$, multiplication by $\eta$ from
$G_3$ lands in $G_2=0$ (dotted), but the Toda bracket (dashed)
jumps over the empty degree.}
\label{fig:chart}
\end{figure}
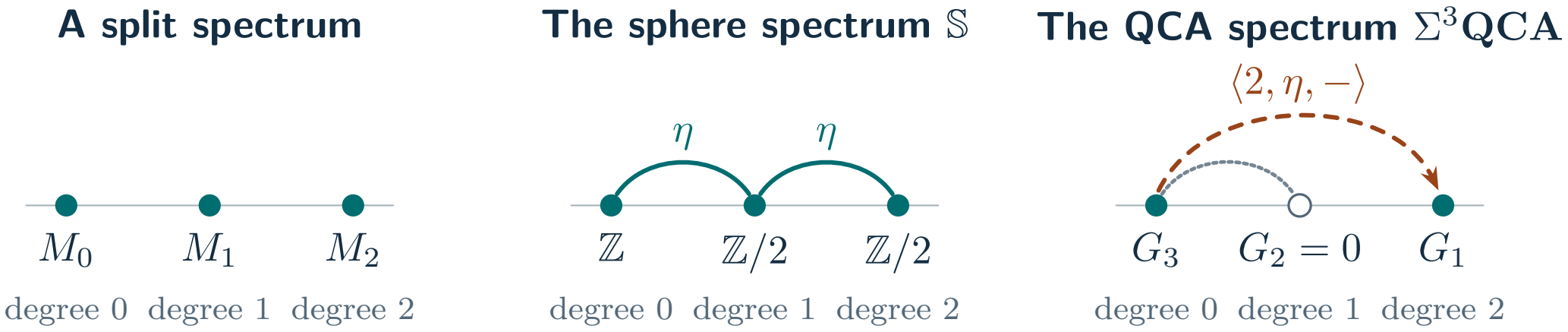

Where should we look for a twist, that is, a failure to split? The
table in
Section~\ref{sec:spectrum} places $G_3$ and $G_1$ two degrees apart,
with $G_2=0$ between them (Figure~\ref{fig:chart}). For
$x\in G_3=\pi_{-3}\Qspec$, the product $x\eta$ lies in $G_2=0$, so
multiplication by $\eta$ cannot detect a failure to split here. The
Toda bracket, however, is defined for every $x\in G_3$:
\[
   \toda{x}\in G_1/2G_1\ \cong\ \pos/(\pos)^2 .
\]
On the left we write $G_1$ additively. On the right, the GNVW index
identifies the quotient with the group of positive rationals modulo
squares.

We show that the bracket is nonzero, so the QCA spectrum does not
split. This is the affirmative answer to the question of
Section~\ref{sec:groups}. There is more to QCA than their
classification groups. To compute the bracket, we use recent
work on three-dimensional QCA.

\subsection{Three-dimensional QCA and the main theorem}\label{sec:halfplane}

That $G_3\neq0$ was shown only recently. The half-plane invariant
$I$ introduced in~\cite{Yang} detects the chiral $\Z_p$ QCA
of~\cite{Sun} for every odd prime $p$. In particular, the chiral
$\Z_3$ QCA is nontrivial. Kwan, Long and
Haah proved nontriviality of the three-fermion QCA~\cite{KLH}.

It turns out that $I$ tells us much more than the nontriviality of
$G_3$. It computes the bracket $\toda{-}$, and so it answers our
question as well. We recall its definition.

\topic{The Brauer swap and its truncation}
For $x=[\B]\in\Br_2$, stack two copies of~\eqref{eq:factor}.
Exchange the $\B$ factors and fix the $\D$ factors. This
\emph{Brauer swap} $\tau$ is a planar QCA with $\tau^2=\id$. We reuse
the letter $\tau$ on purpose, since Section~\ref{sec:idea} explains that the
Brauer swap is the loop $\tau$ of Section~\ref{sec:primer} for this
$x$.

A \emph{half-plane truncation} of a planar circuit $c$ is a QCA $t$
that agrees with $c$ far above a line, which we call the cut, and
with the identity far below it.
For instance, keep just the gates supported in the upper half-plane.
Since $G_2=0$, the swap becomes a circuit after stabilization, so it
has truncations.

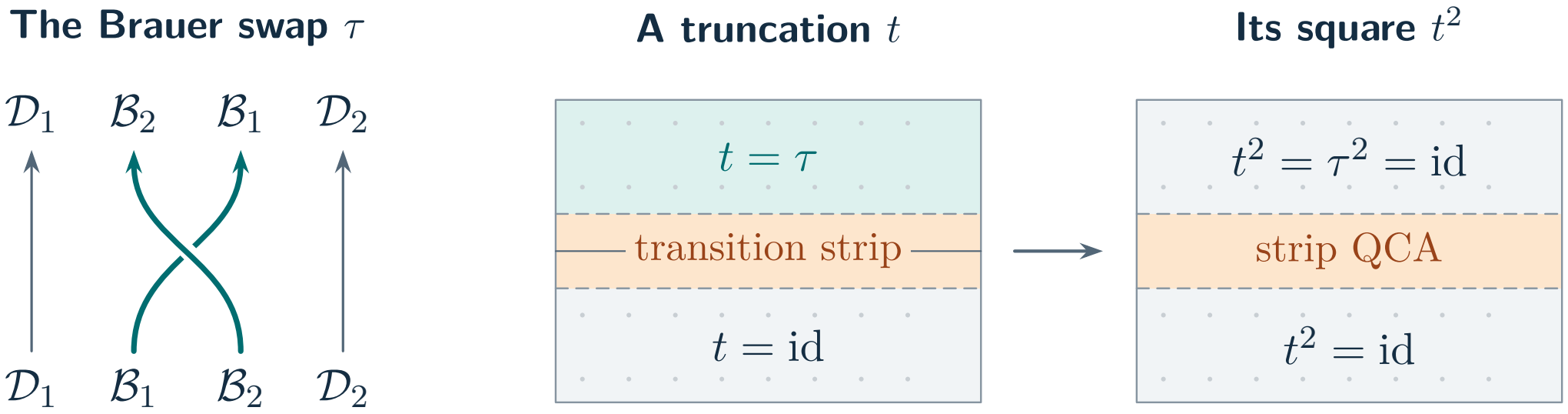
\begin{figure}[!ht]
\centering
\begin{tikzpicture}[text=ink,draw=ink,thick,line cap=round,line join=round,
  >={Stealth[length=2.0mm,width=1.4mm]},
  heading/.style={font=\sffamily\bfseries\small},
  note/.style={font=\small,align=center,inner sep=1pt},
  guide/.style={line width=.45pt,slate!70},
  boundary/.style={draw=ink,line width=.85pt}]
\node[heading] at (0,1.92) {The Brauer swap $\tau$};
\node[heading] at (5,1.92) {A truncation $t$};
\node[heading] at (10,1.92) {Its square $t^2$};
\foreach \a/\b/\c in {-1.34/{\D_1}/{\D_1},-.46/{\B_1}/{\B_2},.46/{\B_2}/{\B_1},1.34/{\D_2}/{\D_2}}{
  \node at (\a,-1.18) {$\b$};
  \node at (\a, 1.18) {$\c$};}
\foreach \a in {-1.34,1.34} \draw[->,slate,semithick] (\a,-.86)--(\a,.87);
\draw[->,sea,line width=1.35pt] (-.46,-.86)..controls(-.46,-.06)and(.46,.06)..(.46,.87);
\draw[->,sea,line width=1.35pt,preaction={draw=white,line width=4pt,-}]
 (.46,-.86)..controls(.46,-.06)and(-.46,.06)..(-.46,.87);
\foreach \xc/\topcolor in {5/mist,10/cloud}{
  \begin{scope}[xshift=\xc cm]
    \fill[cloud] (-1.83,-1.3)rectangle(1.83,1.3);
    \fill[\topcolor] (-1.83,.32) rectangle (1.83,1.3);
    \fill[sand] (-1.83,-.32) rectangle (1.83,.32);
    \foreach \x in {-1.6,-1.2,...,1.6}
      \foreach \y in {-1.10,-.55,.55,1.10}
        \fill[slate!32] (\x,\y) circle(.57pt);
    \draw[guide] (-1.83,-1.3)rectangle(1.83,1.3);
    \draw[guide,densely dashed](-1.83,.32)--(1.83,.32) (-1.83,-.32)--(1.83,-.32);
  \end{scope}}
\node[text=sea] at (5,.81) {$t=\tau$};
\node at (5,-.81) {$t=\id$};
\draw[slate,thin] (3.17,0)--(6.83,0);
\node[text=rust,fill=sand,inner sep=2pt,font=\small] at (5,0) {transition strip};
\node at (10,.81) {$t^2=\tau^2=\id$};
\node at (10,-.81) {$t^2=\id$};
\node[text=rust,fill=sand,inner sep=1pt,font=\small] at (10,0) {strip QCA};

\draw[->,slate] (7.12,0)--(7.88,0);
\end{tikzpicture}
\caption{On the left, the Brauer swap exchanges $\B_1$ and $\B_2$ and
fixes $\D_1$ and $\D_2$, read from bottom to top. The other two panels
show the plane, with a strip wide enough to contain the transition
regions of both $t$ and $t^2$.}
\label{fig:truncation}
\end{figure}

Far above the cut both applications of $t$ agree with $\tau$, so
$t^2=\id$ there. Far below, $t$ itself is the identity. Thus $t^2$
acts only in a strip of bounded width (Figure~\ref{fig:truncation}).
Group the sites across the strip into a chain and take the GNVW
index. This gives the half-plane invariant, in its stabilized
form~\cite{Yang},
\[
      I(\B)=[\ind(t^2)]\in\pos/(\pos)^2.
\]
Any other truncation has the form $t\gamma$ with $\gamma$ supported
in a strip, and replacing $t$ by $t\gamma$ multiplies the index by
$\ind(\gamma)^2$. So $I(\B)$ does not depend on the choice of $t$.

\Needspace{10\baselineskip}
\begin{mainthm}
Let $\alpha$ be a three-dimensional QCA, and let
$x=[\alpha]\in G_3=\pi_{-3}\Qspec$. The Toda bracket of $x$ is the
half-plane invariant of the boundary algebra,
\[
   \toda{x}=I(\partial\alpha)\qquad
   \text{in }\ G_1/2G_1\cong\pos/(\pos)^2 .
\]
For the chiral $\Z_3$ QCA this is the class of $3$, which is not a
square. Consequently, the QCA spectrum is not a product of shifted
Eilenberg--Mac Lane spectra.
\end{mainthm}

Through the trivial two-dimensional QCA, three-dimensional QCA are
still tied to one-dimensional ones.

\subsection{Why the theorem holds}\label{sec:idea}

The proof rests on a dictionary between the topology of the spaces
$\Qspace_{d+1}$ and QCA in $d$ dimensions. Points and loops have a
meaning for every $d\geq1$, fillings and spheres for every $d\geq2$,
and the dictionary gives the Toda bracket a concrete meaning.

\topic{A dictionary}
Section~\ref{sec:spectrum} described a model of $\Qspace_3$ by planar
invertible subalgebras. The same construction with $d$-dimensional
invertible subalgebras gives a model of $\Qspace_{d+1}$~\cite{JY}. In
this model, points, loops, disks and spheres all have a meaning.

\emph{Points.} Each $d$-dimensional invertible subalgebra gives a
point, and a full spin algebra lies in the base point component. Path components
are stable classes of invertible subalgebras, so the group
$\pi_0\Qspace_{d+1}=G_{d+1}$ is identified with the Brauer group
$\Br_d$. This is Haah's correspondence~\cite{Haah}.

\emph{Loops.} Each $d$-dimensional QCA, an automorphism of a full spin
algebra, gives a loop at the base point. The loop is null exactly when
the QCA becomes a circuit after stabilization. This is the statement
$\pi_1\Qspace_{d+1}=G_d$.

\emph{Fillings.} Let $c$ be a circuit and cut $\Z^d$ along a
hyperplane. A truncation of $c$ is a QCA $t$ that agrees with $c$ far
above the cut and with the identity far below it, as in
Section~\ref{sec:halfplane}. Write $c=t\,(t^{-1}c)$. Up to a bounded
overlap, $t$ is supported above the cut and $t^{-1}c$ below it. A
QCA supported in a half-space contracts within that half-space, by an
Eilenberg swindle~\cite{JY}. An infinite stack of copies, each pushed
one layer deeper, absorbs one more copy. Contracting each factor on
its own side, and combining the two contractions with the composition
triangle, gives a filling $F_t$ of the loop $c$. Every filling arises
in this way up to homotopy (Section~\ref{subsec:cut}).

\emph{Spheres.} Two truncations $t$ and $t'$ of the same circuit
differ by $\gamma=t^{-1}t'$. This QCA is the identity far from the cut
on both sides, so it is supported near a hyperplane. In effect it is
a $(d-1)$-dimensional QCA. The fillings $F_t$ and $F_{t'}$ glue to a
two-sphere, and this sphere depends only on $\gamma$. It is obtained
by contracting $\gamma$ once above the cut and once below. This is
what $\pi_2\Qspace_{d+1}=G_{d-1}$ means in terms of QCA. A based
two-sphere is a QCA supported on a hyperplane, up to circuits
supported near that hyperplane. For $d=2$, the QCA $\gamma$ lives in a
strip, and the class of its sphere in $\pi_2\Qspace_3=G_1$ is its
GNVW index. Iterating, $k$-spheres correspond to QCA supported near
planes of codimension $k-1$.

The table summarizes the dictionary, together with the objects that
the Main Theorem uses.
\par\medskip
{\centering\renewcommand{\arraystretch}{1.13}
\begin{tabular*}{.94\linewidth}{@{\extracolsep{\fill}}lll@{}}
\toprule
In $\Qspace_{d+1}$ & In QCA & In the Main Theorem ($d=2$)\\
\midrule
Point & invertible subalgebra & boundary algebra $\B$\\
Loop & $d$-dimensional QCA & Brauer swap $\tau$\\
Filling of a null loop & truncation of a circuit & truncation $t$ of $\tau$\\
Two-sphere & QCA on a hyperplane & strip QCA $t^2$\\
\bottomrule
\end{tabular*}\par}
\medskip

\topic{The Toda bracket in this dictionary}
Now take $d=2$ and $x=[\B]\in G_3$. In the model, $x$ is the point
$\B$ of $\Qspace_3$. The loop $\tau$ of Section~\ref{sec:primer}
exchanges two copies of $\B$. Adding the two complementary factors
$\D$ turns it into the Brauer swap, a loop based at the doubled full
spin algebra (Proposition~\ref{prop:swap-action}). Since $G_2=0$, the
Brauer swap is a circuit after stabilization, so it has a truncation
$t$ (Figure~\ref{fig:truncation}), and $F_t$ is a filling of $\tau$.

The bracket compares two fillings of $\tau*\tau$
(Figure~\ref{fig:fillings}). Composing fillings along the composition
triangle corresponds to multiplying truncations. So two copies of
$F_t$ form the filling of $\tau^2=\id$ given by the truncation $t^2$.
The disk $[\tau\mid\tau]$ comes from the relation $\tau^2=\id$ itself,
and it corresponds to the trivial truncation $\id$. These two truncations of the identity
differ by $t^2$, which is supported in a strip. By the dictionary,
the glued sphere is the sphere of the strip QCA $t^2$, and its class
in $\pi_2\Qspace_3=G_1$ is $\ind(t^2)$. This is the Main Theorem.

The ambiguity of the bracket also has a meaning. A truncation is
determined only up to a strip QCA $\gamma$, and replacing $t$ by
$t\gamma$ multiplies $\ind(t^2)$ by $\ind(\gamma)^2$. This matches the
ambiguity $2G_1$ in the bracket.

\topic{What the bracket measures}
If the Brauer swap had a truncation $t$ with $t^2=\id$, then $t$
would be an involution of the plane that acts as the Brauer swap far
above the cut and trivially far below. In general no such truncation exists, and
$t^2$ is the defect. It is a one-dimensional QCA on the cut, and it
records how far $t$ is from squaring to the identity. Its index modulo squares
does not depend on $t$. So the bracket vanishes exactly when, after
stabilization, some truncation of the Brauer swap squares to a circuit
near the cut. For the chiral $\Z_3$ QCA the bracket is the class of
$3$, so no truncation of its Brauer swap does.

\topic{Further results}
Section~\ref{sec:proofs} also proves two refinements. First, $I$
determines the entire $k$-invariant linking $G_3$ to $G_1$
(Theorem~\ref{thm:full}). Second, the failure to split shows up in the
language of anomalies. The $C_2$-action by
the Brauer swap has a class in $\widetilde{\Qspec}^{3}(BC_2)$ that
is nonzero for the chiral $\Z_3$ example. Yet every map from
$\Sigma^3\Qspec$ to a product of shifted Eilenberg--Mac Lane spectra
kills it (Theorem~\ref{thm:swap}). So although a nonzero anomaly
cannot prove that $\Qspec$ is twisted, the twist does produce an
anomaly that no split approximation of $\Qspec$ can see.

\topic{Other dimensions and other settings}
The computation of the bracket in Section~\ref{sec:proofs} works in
every dimension $d\geq2$. For a $d$-dimensional invertible subalgebra
$\B$, the product $[\B]\eta\in G_d$ is the class of the Brauer swap.
When it vanishes, the Brauer swap has truncations $t$ along a
hyperplane, and $\toda{[\B]}$ is the class of $t^2$ in
$G_{d-1}/2G_{d-1}$ for each of them (Section~\ref{subsec:toda}).
Besides the model by invertible subalgebras, the arguments use only
the Eilenberg swindle on half-spaces, the delooping by cutting along a
hyperplane, and the analogue of Whitehead's lemma. So they apply to
other versions of the QCA spectrum with these properties, such as the
spectra over commutative rings~\cite{JY} for which the analogue of
Whitehead's lemma holds. Only the groups $G_d$, and with them the
group in which the bracket lies, change.

\topic{A question}
The author conjectured that if $\B$ hosts an abelian anyon theory $M$,
then $I(\B)$ is the class of $|M|$, the square of the total quantum
dimension of $M$~\cite{Yang}. By the Main Theorem, this would compute
the Toda bracket of a three-dimensional QCA from the anyons on its
boundary. Is there a reason for this in homotopy theory?

\subsection*{Acknowledgments}
The author thanks Mark Behrens for his hospitality during the author's
visit to the University of Notre Dame, and for inspiring this work.
The exposition was drafted and revised with the help of the AI
assistants Claude Opus 5.5 (Anthropic) and GPT-6.3 (OpenAI). The author checked the mathematics and the references and
is responsible for the content.
\Needspace{16\baselineskip}
\section{Proofs}\label{sec:proofs}

This section proves the claims of Section~\ref{sec:intro}, or gives
references for them, in the order of Section~\ref{sec:idea}. Sections~\ref{subsec:model}
and~\ref{subsec:cut} prove the dictionary in every dimension,
Section~\ref{subsec:toda} proves the Main Theorem with it, and
Section~\ref{subsec:further} proves the two refinements. The table
locates each entry of Section~\ref{sec:idea}.
\par\medskip
{\centering\renewcommand{\arraystretch}{1.13}
\begin{tabular*}{.94\linewidth}{@{\extracolsep{\fill}}lll@{}}
\toprule
Entry of Section~\ref{sec:idea} & Statement & Subsection\\
\midrule
Points & Proposition~\ref{prop:points} & \ref{subsec:model}\\
Loops & Lemma~\ref{lem:whitehead} & \ref{subsec:model}\\
Fillings & Proposition~\ref{prop:fillings}(c) & \ref{subsec:cut}\\
Spheres & Lemma~\ref{lem:delta}, Proposition~\ref{prop:fillings}(b) & \ref{subsec:cut}\\
The Toda bracket in this dictionary & Proposition~\ref{prop:swap-action}, Main Theorem & \ref{subsec:toda}\\
What the bracket measures & Proposition~\ref{prop:measures} & \ref{subsec:toda}\\
Further results & Theorems~\ref{thm:full} and~\ref{thm:swap} & \ref{subsec:further}\\
Other dimensions & Remark at the end of~\ref{subsec:toda} & \ref{subsec:toda}\\
\bottomrule
\end{tabular*}\par}
\medskip

\subsection{Points and loops}\label{subsec:model}

\topic{The model}
For a region $Y\subset\Z^d$, let $\mathcal F(Y)$ be the groupoid whose
objects are invertible subalgebras on $Y$ as in~\eqref{eq:factor},
each with its ambient spin algebra, and whose arrows are local
$*$-isomorphisms, that is, $*$-isomorphisms that, together with their
inverses, enlarge supports by at most a fixed distance. A full spin
algebra is an invertible subalgebra with trivial commutant, so it is
an object too. Stacking makes $\mathcal F(Y)$ symmetric monoidal, and
Segal's group completion~\cite{Segal} turns it into a connective
spectrum $K(Y)$, with zeroth space $K(Y)_0$.

We use the following results of Ji and the author. The height of a
point of $\Z^d$ is its last coordinate, and $\ell$ denotes the
hyperplane of height zero, identified with $\Z^{d-1}$.

\begin{prop}[{\cite{JY}}]\label{prop:JY}
Let $d\geq1$.
\begin{enumerate}
\item[(i)] $K(\Z^d)$ is the connective cover of $\Sigma^{d+1}\Qspec$.
In particular $K(\Z^d)_0\simeq\Qspace_{d+1}$, and we identify the two.
Full spin algebras lie in the base point component.
\item[(ii)] For a half-space $H\subset\Z^d$ of points of height at
least, or at most, a given value, the base point component of
$K(H)_0$ is contractible, by an Eilenberg swindle.
\item[(iii)] Let $d\geq2$. Extending invertible subalgebras from $\ell$
to $\Z^d$ through the upper or through the lower half-space gives the
same map $\Qspace_d\to\Qspace_{d+1}$. By~(ii), on base point
components it has a nullhomotopy through each half-space. Following
the lower one backwards and the upper one forwards gives the structure
map $\Qspace_d\simeq\Omega\Qspace_{d+1}$ on base point components, up
to orientation.
\end{enumerate}
\end{prop}

\begin{prop}[Points {\cite{JY}}]\label{prop:points}
For $d\geq1$, $\pi_0K(\Z^d)=\Br_d$. The resulting isomorphism
$\Br_d\cong G_{d+1}$ is inverse to Haah's map
$[\alpha]\mapsto[\partial\alpha]$.
\end{prop}

In particular a planar invertible subalgebra $\B$ has a class
$[\B]\in G_3$, and $[\partial\alpha]=[\alpha]$ for every
three-dimensional QCA $\alpha$.

\topic{Loops}
A spin algebra on $Y$ is given by its site dimensions $q=(q_y)$. Write
$S_q$ for it and $\Gamma_q(Y)$ for its group of QCA. When $q_y$
divides $q'_y$ for all $y$, adding identity ancillas embeds
$\Gamma_q(Y)$ in $\Gamma_{q'}(Y)$. Let $\Gamma(Y)$ be the colimit, with
the conventions of~\cite{JY}. It is the group of QCA on $Y$ up to
stabilization, and finitely many elements and relations in it live at
a single stage $q$. Let $C(Y)\subset\Gamma(Y)$ be the subgroup of QCA
that, after stabilization, are circuits with gates in $Y$. A QCA
$g\in\Gamma_q(Y)$ is an arrow from $S_q$ to itself, hence a loop at
the point $S_q$ of $K(Y)_0$.

\topic{Based maps from group actions}
Let $\mathcal S$ be a symmetric monoidal groupoid in which stacking
with a fixed object is faithful, such as $\mathcal F(Y)$ or the
groupoid of finite sets. Quillen's category $\mathcal S^{-1}\mathcal S$
has as objects the pairs $(a,b)$ of objects of $\mathcal S$, standing
for $b-a$, and its classifying space is the zeroth space of the group
completion~\cite{Weibel}. The base point is the pair of unit objects.
For every object $S$, the pair $(S,S)$ represents zero, and stacking
with $S$ in both entries gives a canonical arrow from the base point to
it. A group $G$ acting on $S$ acts on $(S,S)$ through the second entry.
This gives a map from $BG$ to the zeroth space with vertex at $(S,S)$,
and the canonical arrow makes it a based map, the \emph{based map of
the action}. A symmetric monoidal functor carries the based map of an
action to the based map of the image action. Stacking $S$ with a fixed
object on which $G$ acts trivially does not change the based map, and
an isomorphism of actions gives a based homotopy. For a spectrum $E$, a
map of spectra from the suspension spectrum $\Sigma^\infty Z$ of a
based space $Z$ to $E$ is the same as a based map $Z\to E_0$, and we
use the same name for both.

For the actions of $\Gamma_q(Y)$ on $S_q$, adding ancillas in both
entries makes these based maps compatible, and as in~\cite{JY} they
assemble into a based map
\[
   j_Y\colon B\Gamma(Y)\longrightarrow K(Y)_0 ,
\]
natural in $Y$, that is, compatible with extension by identity sites.

\begin{lemma}[Whitehead's lemma for QCA {\cite{JY}}]\label{lem:whitehead}
For every region $Y$, the subgroup $C(Y)$ is normal, it equals the
commutator subgroup of $\Gamma(Y)$, and $j_Y$ induces an isomorphism
$\Gamma(Y)/C(Y)\cong\pi_1K(Y)$. For $Y=\Z^d$, $d\geq1$, it is the
isomorphism $G_d=\pi_0\Qspace_d\cong\pi_1\Qspace_{d+1}$ given
by~\eqref{eq:deloop}.
\end{lemma}

So a QCA $\gamma$ on $\Z^d$ gives the loop $j_{\Z^d}[\gamma]$ in
$\Qspace_{d+1}$, and this loop is null exactly when
$\gamma\in C(\Z^d)$. For $d=2$ we get $\pi_1\Qspace_3=G_2$, which is
zero~\cite{FH,Haah}.

\subsection{Fillings and spheres}\label{subsec:cut}

Fix $d\geq2$, and write $\Gamma=\Gamma(\Z^d)$ and $C=C(\Z^d)$. We
compose QCA as maps, $cc'=c\circ c'$, and concatenate paths in the
same order, so that $\beta*\beta'$ runs through $\beta'$ first. The cut
is $\ell$. For $r\geq0$ put
\[
 H_\pm(r)=\{y\in\Z^d:\ \pm y_d\geq-r\},\qquad
 W_r=H_+(r)\cap H_-(r),
\]
so that $W_0=\ell$. A QCA on a region extends by the identity to
$\Z^d$, compatibly with stabilization, so $\Gamma(Y)\subset\Gamma$.
Put
\[
 G_\pm=\bigcup_r\Gamma(H_\pm(r)),\qquad
 T=\bigcup_r\Gamma(W_r),\qquad
 N=\bigcup_r C(W_r).
\]
A QCA that fixes the algebra of the complement of a region $Y$
preserves its commutant, the algebra of $Y$, so it is the extension of
its restriction to $Y$. Hence $G_+$ consists of the QCA that act as the
identity far below the cut, $G_-$ of those that act as the identity far
above it, and $T=G_+\cap G_-$ of those supported in a slab $W_r$
along the cut, a strip when $d=2$. The group $N$ consists of the QCA
that, after stabilization, are circuits with gates in such a slab. The
groups $G_\pm$ and $T$ are normal in $\Gamma$. Indeed, if $a$ fixes
every observable supported outside $Y$ and $g^{\pm1}$ enlarge supports
by at most $R$, then $gag^{-1}$ fixes every observable supported
outside the $R$-neighborhood of $Y$.

\begin{lemma}\label{lem:trunc}
The groups $G_\pm$ are perfect and contained in $C$. Let $c\in C$. A
QCA $t$ is a truncation of $c$ exactly when $t\in G_+$ and
$t^{-1}c\in G_-$, and such $t$ exist. If $t$ is one truncation of $c$,
the others are $t\gamma$ with $\gamma\in T$. If $c^2=\id$, then
$t^2\in T$.
\end{lemma}

\begin{proof}
Let $H=H_\pm(r)$. By Proposition~\ref{prop:JY}(ii) and
Lemma~\ref{lem:whitehead}, the group $\Gamma(H)/C(H)\cong\pi_1K(H)$ is
trivial. So $\Gamma(H)=C(H)$ is perfect and contained in $C$. The same
holds for the unions $G_\pm$.

A QCA $t$ acts as the identity far below the cut exactly when
$t\in G_+$, and it agrees with $c$ far above exactly when
$t^{-1}c\in G_-$. To construct $t$, write a stabilization of $c$ as a
circuit with $m$ layers whose gates have diameter at most $b$, and keep
in each layer only the gates contained in $H_+(0)$. The result $t$ lies
in $G_+$. Let $O$ be an observable supported above height $mb$. Before
each of the $m$ layers acts, its image is supported above height $b$,
so every gate that meets this support lies in $H_+(0)$ and was kept.
Hence $t(O)=c(O)$.

If $t$ and $t'$ are truncations of $c$, then $t^{-1}t'\in G_+$ and
$t^{-1}t'=(t^{-1}c)(t'^{-1}c)^{-1}\in G_-$, so $t^{-1}t'\in T$.
Conversely $t\gamma$ is a truncation for $\gamma\in T$. If $c^2=\id$,
write $w=t^{-1}c$. Then $t^2=cw^{-1}cw^{-1}=(cw^{-1}c^{-1})w^{-1}$,
which lies in $G_-$ by normality and in $G_+$ since $t$ does.
\end{proof}

\topic{The group of fillings}
Let $j\colon BC\to\Qspace_{d+1}$ be the restriction of $j_{\Z^d}$. A
point of the homotopy fiber of $j$ is a point of $BC$ together with a
path from its image under $j$ to the base point. Let $L$ be the fundamental group
of the homotopy fiber. An element of $L$ is represented by a loop
$\beta$ in $BC$ together with a filling of the loop $j\circ\beta$.
Since $\pi_2BC=0$, and since $j$ sends $C=[\Gamma,\Gamma]$ to zero in
$\pi_1\Qspace_{d+1}=G_d$ by Lemma~\ref{lem:whitehead}, the exact
homotopy sequence gives an extension
\[
  1\longrightarrow\pi_2\Qspace_{d+1}\longrightarrow L
  \xrightarrow{\ p\ }C\longrightarrow 1 .
\]
The kernel is central. Indeed, the loop space $\Omega\Qspace_{d+1}$
acts on the homotopy fiber by appending loops to paths. On fundamental
groups this gives a homomorphism $\pi_2\Qspace_{d+1}\times L\to L$ that
restricts to the inclusion on the first factor and to the identity on
$L$, so the images of the two factors commute.
By~\eqref{eq:deloop}, $\pi_2\Qspace_{d+1}\cong G_{d-1}$, canonically up
to a sign that we fix in Lemma~\ref{lem:delta}. We write $G_{d-1}$
multiplicatively inside $L$.

Fix $c\in C$, and let $[c]$ be the loop in $BC$ given by the edge
labelled $c$. Since $BC$ has no higher homotopy groups, the component
of $[c]$ in the loop space of $BC$ is contractible. So the elements of
$L$ over $c$ are the fillings of the loop $j[c]$, up to homotopy
relative to the boundary. We call them fillings of $c$. The product of
a filling of $c$ and a filling of $c'$ concatenates the two fillings
and then transports the result along the image under $j$ of the
composition triangle $[c\mid c']$, which is a homotopy from
$j[c]*j[c']$ to $j[cc']$. This is what it means to compose fillings
along the composition triangle. For two fillings $F_1$ and $F_0$ of
$c$, the element $F_1F_0^{-1}$ lies in $G_{d-1}$, and it is the sphere
glued from $F_1$ and the reversed $F_0$, as in
Section~\ref{sec:primer}. Indeed, it is represented by a loop that runs
over $[c]$ and back, and contracting this backtrack in $BC$ closes the
two fillings up into the glued sphere. We orient the inclusion of
$G_{d-1}$ accordingly.

\begin{lemma}\label{lem:sections}
There are unique homomorphisms $s_\pm\colon G_\pm\to L$ with
$p\circ s_\pm=\id$. For $c\in C$, any $\widetilde c\in L$ over $c$,
and $a\in G_\pm$,
\begin{equation}\label{eq:conj}
  \widetilde c\,s_\pm(a)\,\widetilde c^{-1}=s_\pm(cac^{-1}).
\end{equation}
\end{lemma}

\begin{proof}
Let $H=H_\pm(r)$. Since $j_Y$ is natural in $Y$, the restriction of
$j$ to $B\Gamma(H)$ factors through $K(H)_0$, whose base point
component is contractible by Proposition~\ref{prop:JY}(ii). A based
contraction lifts $B\Gamma(H)\to BC$ to the homotopy fiber, and on
fundamental groups this gives a homomorphic section over $\Gamma(H)$.
Since $G_{d-1}$ is central, two such sections differ by a homomorphism
$\Gamma(H)\to G_{d-1}$, which vanishes because $\Gamma(H)$ is perfect.
So the section over $\Gamma(H)$ is unique, the sections for different
$r$ are compatible, and together they define $s_\pm$, which is unique
since $G_\pm$ is perfect. As $G_\pm$ is normal,
$a\mapsto\widetilde c\,s_\pm(c^{-1}ac)\,\widetilde c^{-1}$ is another
homomorphic section over $G_\pm$, and uniqueness
gives~\eqref{eq:conj}.
\end{proof}

Thus $s_\pm(a)$ is the filling of $a$ obtained by contracting $a$
within a half-space, as in Section~\ref{sec:idea}.

\topic{Slab QCA}
Grouping the sites of each column $\{y'\}\times[-r,r]$ of $W_r$, with
$y'\in\Z^{d-1}$, into one site turns $W_r$ into $\Z^{d-1}$ and a QCA
on $W_r$ into a QCA on $\Z^{d-1}$. A layer of gates of diameter at
most $b$ in $W_r$ meets each column in at most $2r+1$ gates, and each
gate meets at most $(b+1)^{d-1}$ columns, so after grouping it splits
into finitely many layers on $\Z^{d-1}$. Conversely, a circuit on
$\Z^{d-1}$ expands to a circuit in $W_r$, with added ancillas placed
on $\ell$. Enlarging $r$, or adding ancillas, changes the grouped QCA
only by identity ancillas and by reordering the tensor factors at each
site, which is a circuit of depth one. Hence grouping gives an
isomorphism
\begin{equation}\label{eq:stripab}
   T/N\xrightarrow{\ \cong\ }G_{d-1},\qquad \gamma\longmapsto\bar\gamma,
\end{equation}
and every class is represented by a QCA on $\ell$. By
Lemma~\ref{lem:whitehead}, $N=[T,T]$. For $d=2$, the index
$\ind(\gamma)$ of Section~\ref{sec:halfplane} is the GNVW index of
$\bar\gamma$, and it identifies $G_1$ with $\pos$~\cite{GNVW}.

\begin{lemma}\label{lem:delta}
For $\gamma\in T$, the element $s_+(\gamma)\,s_-(\gamma)^{-1}$ of
$G_{d-1}\subset L$ is $\bar\gamma$.
\end{lemma}

\begin{proof}
Both $s_+(\gamma)$ and $s_-(\gamma)$ lie over $\gamma$, so
$\delta(\gamma)=s_+(\gamma)\,s_-(\gamma)^{-1}$ lies in $G_{d-1}$. Since
$G_{d-1}$ is central,
\[
  \delta(\gamma\gamma')
  =s_+(\gamma)\,\delta(\gamma')\,s_-(\gamma)^{-1}
  =\delta(\gamma')\,\delta(\gamma),
\]
so $\delta$ is a homomorphism. It vanishes on $[T,T]=N$, as does
$\gamma\mapsto\bar\gamma$. By~\eqref{eq:stripab} it therefore suffices
to prove $\delta(\gamma)=\bar\gamma$ for $\gamma\in\Gamma(\ell)$.

Let $\gamma\in\Gamma(\ell)$, so $\gamma\in\Gamma(H_\pm(0))$. By
Lemma~\ref{lem:sections}, the section over $\Gamma(H_\pm(0))$ does not
depend on the contraction used to construct it. We use the
contractions of Proposition~\ref{prop:JY}(iii). By naturality, the
restriction of $j$ to $B\Gamma(\ell)$ is $j_\ell$ followed by the
extension map $\Qspace_d\to\Qspace_{d+1}$. So, by the description of
$F_1F_0^{-1}$ above, $\delta(\gamma)$ is the sphere that, over each
point of the loop $j_\ell[\gamma]$, follows the lower nullhomotopy
backwards and the upper one forwards. By
Proposition~\ref{prop:JY}(iii), this is the image of the loop
$j_\ell[\gamma]$ under the structure map, which is $\bar\gamma$ by
Lemma~\ref{lem:whitehead}. This holds up to orientation, and we choose
the sign of $\pi_2\Qspace_{d+1}\cong G_{d-1}$ so that no sign appears.
For $d=2$ the other choice would replace each index by its inverse,
which has the same class modulo squares since
$\lambda^{-1}=\lambda\cdot\lambda^{-2}$.
\end{proof}

\topic{Truncations give fillings}
For a truncation $t$ of $c\in C$ put
\[
   F_t=s_+(t)\,s_-(t^{-1}c)\in L .
\]
It lies over $t\cdot t^{-1}c=c$, so it is a filling of $c$. It depends
on $c$ as well as on $t$, but $c$ will always be clear. It
contracts $t$ above the cut and $t^{-1}c$ below it, and composes the
two contractions along the composition triangle, as in
Section~\ref{sec:idea}.

\begin{prop}\label{prop:fillings}
Let $t$ be a truncation of $c\in C$.
\begin{enumerate}
\item[(a)] If $t'$ is a truncation of $c'\in C$, then $tt'$ is a
truncation of $cc'$, and $F_tF_{t'}=F_{tt'}$.
\item[(b)] For $\gamma\in T$, $F_{t\gamma}=F_t\,\bar\gamma$. So the
sphere glued from $F_{t\gamma}$ and $F_t$ is $\bar\gamma$, which
depends only on $\gamma$. For $d=2$ its index is $\ind(\gamma)$.
\item[(c)] Every filling of $c$ is $F_{t'}$ for some truncation $t'$
of $c$. Two truncations $t'$ and $t''$ give the same filling exactly
when $t'^{-1}t''\in N$.
\end{enumerate}
\end{prop}

\begin{proof}
(a) Since $G_-$ is normal,
$(tt')^{-1}cc'=t'^{-1}(t^{-1}c)t'\cdot t'^{-1}c'$ lies in $G_-$, so
$tt'$ is a truncation of $cc'$. Applying~\eqref{eq:conj} to the
element $s_+(t')^{-1}$ over $t'^{-1}$ gives
$s_-(a)\,s_+(t')=s_+(t')\,s_-(t'^{-1}at')$ for $a\in G_-$. Hence
\[
  F_tF_{t'}=s_+(t)\,s_-(t^{-1}c)\,s_+(t')\,s_-(t'^{-1}c')
  =s_+(tt')\,s_-\bigl((tt')^{-1}cc'\bigr)=F_{tt'}.
\]
(b) An element $\gamma\in T$ is a truncation of $\id$, and
$F_\gamma=s_+(\gamma)s_-(\gamma^{-1})=\bar\gamma$ by
Lemma~\ref{lem:delta}. By~(a), $F_{t\gamma}=F_tF_\gamma=F_t\,\bar\gamma$.
Since $G_{d-1}$ is central, the glued sphere $F_{t\gamma}F_t^{-1}$ is
$\bar\gamma$.

(c) Let $F$ be a filling of $c$. Then $FF_t^{-1}\in G_{d-1}$, so
by~\eqref{eq:stripab} it is $\bar\gamma$ for some $\gamma\in T$, and
$F=F_t\,\bar\gamma=F_{t\gamma}$ by~(b). By Lemma~\ref{lem:trunc} two
truncations of $c$ have the form $t'$ and $t'\gamma$ with
$\gamma\in T$. By~(b) and~\eqref{eq:stripab},
$F_{t'\gamma}=F_{t'}$ exactly when $\gamma\in N$.
\end{proof}

In the words of Section~\ref{sec:idea}, every filling comes from a
truncation, in every dimension $d\geq2$. Every element of
$\pi_2\Qspace_{d+1}=G_{d-1}$ is the sphere $\bar\gamma$ of a QCA
$\gamma$ supported near the cut, and it vanishes exactly when $\gamma$
is, after stabilization, a circuit with gates near the cut. Iterating
the construction of Proposition~\ref{prop:JY}(iii) identifies
$\pi_k\Qspace_{d+1}$, for $1\leq k\leq d$, with
$\pi_1\Qspace_{d+2-k}=G_{d+1-k}$, the group of QCA on a plane of
codimension $k-1$ in $\Z^d$ up to circuits on that plane. Finally,
part~(a) says that composing fillings along the composition triangle
corresponds to multiplying truncations.

\begin{remark}
Ludewig showed that QCA form a coarse homology theory~\cite{Lud}. In
that language, the contractibility of half-spaces in
Proposition~\ref{prop:JY}(ii) corresponds to the vanishing on flasque
spaces, and the cut construction of Proposition~\ref{prop:JY}(iii) to
the Mayer--Vietoris sequence for the decomposition of $\Z^d$ into two
half-spaces. Lemma~\ref{lem:delta} makes the resulting isomorphism
$T/N\cong\pi_2\Qspace_{d+1}$ explicit in terms of truncations.
\end{remark}

\subsection{The Toda bracket}\label{subsec:toda}

From now on $d=2$.

\topic{The bracket as a map of $\mathbb RP^2$}
Let $C_2=\{\id,\tau\}$. In $BC_2$ the edge $[\tau]$ is a loop, and the
composition triangle $[\tau\mid\tau]$ has edges $[\tau]$, $[\tau]$ and
$[\id]$, which is collapsed to the vertex. So the triangle is a disk
attached to the loop $[\tau]$ by a map of degree two, and the
two-skeleton of $BC_2$ is $\mathbb RP^2$. A based map
$f\colon\mathbb RP^2\to Z$ is thus a loop $f[\tau]$ together with a
filling $f[\tau\mid\tau]$ of $f[\tau]*f[\tau]$. If $f[\tau]$ is null
and $F$ is a filling of it, let $S(f,F)\in\pi_2Z$ be the sphere glued
from two copies of $F$ and the reversed $f[\tau\mid\tau]$, as in
Figure~\ref{fig:fillings}.

\begin{lemma}\label{lem:rp2}
Let $f\colon\mathbb RP^2\to Z$ be a based map whose loop $f[\tau]$ is
null. The classes $S(f,F)$, for all fillings $F$ of $f[\tau]$, form
one coset of $2\pi_2Z$. It depends only on the based homotopy class of
$f$, and it is $2\pi_2Z$ if $f$ is null.
\end{lemma}

\begin{proof}
Two fillings of $f[\tau]$ differ by a sphere $b$, and replacing $F$ by
$F+b$ changes $S(f,F)$ by $2b$. Let $f_u$, $0\leq u\leq1$, be a based
homotopy. Its restriction to the loop is a homotopy of loops, and
attaching it as a collar to a filling $F_0$ of $f_0[\tau]$ gives
fillings $F_u$ of $f_u[\tau]$ that vary continuously. Then
$S(f_u,F_u)$ is a homotopy of spheres. For the constant map we may take
the constant filling, which gives $0$.
\end{proof}

Now let $C_2$ act on a two-element set by transposition. Group
completing finite sets under disjoint union gives
$\Sph$~\cite{BP,Segal}, so the based map of this action is a map
$\sigma\colon\Sigma^\infty BC_2\to\Sph$. On $\mathbb RP^2$ it consists
of the loop $\tau$ and the disk $[\tau\mid\tau]$ of
Section~\ref{sec:primer}, moved to the base point. The loop
represents $\eta$, because $\pi_1\Sph$ is the abelianization of the
infinite symmetric group, which is detected by the sign, and a
transposition is odd.

Let $E$ be a spectrum and $x\in\pi_0E$, viewed as $x\colon\Sph\to E$.
On $\mathbb RP^2$, the map $x\sigma$ consists of the images of $\tau$
and $[\tau\mid\tau]$ in $E_0$, and its loop represents $x\eta$. So if
$x\eta=0$, the bracket of Section~\ref{sec:primer} is the coset of the
classes $S(x\sigma,F)$. By Lemma~\ref{lem:rp2} it is a single coset of
$2\pi_2E$ and depends only on $x$. It is natural in $E$, since maps of
spectra carry fillings to fillings.

We write $[-,-]$ for homotopy classes of maps of spectra. Let
$\phi=(\phi_i)$ be a map from $E$ to a product
$\prod_i\Sigma^{n_i}HM_i$. If $n_i\neq0$, then
$\phi_ix\in\pi_0\Sigma^{n_i}HM_i=0$. If $n_i=0$, then $\phi_ix\sigma$
lies in $[\Sigma^\infty BC_2,HM_i]=\widetilde H^0(BC_2;M_i)=0$. A map
into a product is determined by its components, so $\phi x\sigma=0$.
If $E$ is split, taking $\phi$ to be an equivalence gives $x\sigma=0$,
and $\toda{x}=0$ by Lemma~\ref{lem:rp2}, as stated in
Section~\ref{sec:primer}.

\topic{The Brauer swap}
Let $\B$ be a planar invertible subalgebra with commutant $\D$, and
regard $\A_{\rm slab}$ in~\eqref{eq:factor} as a full spin algebra
$\A$ on $\Z^2$. The Brauer swap $\tau$ is a QCA on $\A\otimes\A$ with
$\tau^2=\id$, so it defines a homomorphism $C_2\to\Gamma=C$. We write
$j|_{BC_2}$ for the composite of $j$ with the induced map $BC_2\to BC$.
As in Section~\ref{sec:halfplane}, a truncation of $\tau$ means a
truncation of some stabilization of $\tau$.

\begin{prop}\label{prop:swap-action}
Let $x=[\B]\in G_3=\pi_0\Sigma^3\Qspec$. Then $x\sigma=j|_{BC_2}$, as
based maps $BC_2\to\Qspace_3$ up to based homotopy. In particular, on
$\mathbb RP^2$, $x$ carries $\tau$ and $[\tau\mid\tau]$ to the loop
$j[\tau]$ of the Brauer swap and its composition triangle
$j[\tau\mid\tau]$.
\end{prop}

\begin{proof}
The symmetric monoidal functor that sends a finite set $J$ to
$\bigotimes_{J}\B$, and a bijection to the corresponding permutation of
the factors, sends a point to $\B$. So it induces a map
$\Sph\to K(\Z^2)$, whose composite with $K(\Z^2)\to\Sigma^3\Qspec$ is
$x$. The functor carries the action on a two-element set to the
action of $C_2$ on $\B\otimes\B$ by exchanging the factors, so
$x\sigma$ is the based map of the latter. Stacking with $\D\otimes\D$,
on which $C_2$ acts trivially, does not change it. Regrouping factors
and multiplying gives a local isomorphism
$\mu\colon\B\otimes\B\otimes\D\otimes\D\to\A\otimes\A$ that intertwines
the exchange of the two copies of $\B$ with $\tau$. So $\mu$ is an
isomorphism of actions, and the based maps of the two actions are based
homotopic. The based map of the action of $\tau$ on $\A\otimes\A$ is
$j|_{BC_2}$, by construction of $j_{\Z^2}$.
\end{proof}

\begin{proof}[Proof of the Main Theorem]
Let $\B$ be a planar invertible subalgebra and $x=[\B]\in G_3$. For
$\B=\partial\alpha$ we have $x=[\alpha]$ by
Proposition~\ref{prop:points}. Let $t$ be a truncation of the Brauer
swap $\tau$. It exists by Lemma~\ref{lem:trunc}, and $t^2\in T$ is
supported in a strip along the cut. By
Proposition~\ref{prop:swap-action} and Lemma~\ref{lem:rp2}, $\toda{x}$
is the coset of $S(f,F)$, where $f$ is the restriction of $j|_{BC_2}$
to $\mathbb RP^2$ and $F$ is any filling of the loop $j[\tau]$. We take
$F=F_t$. Signs play no role, since every element of $G_1/2G_1$ has
order at most two.

The class $S(f,F_t)$ is the product $F_tF_t$ in $L$. Indeed, this
product lies over $\tau^2=\id$. It is obtained by concatenating two
copies of $F_t$ and transporting the result along $j[\tau\mid\tau]$,
whose third edge is constant. The result is a filling of the constant
loop, that is, a sphere, and it is the sphere glued from two copies of
$F_t$ and the reversed $j[\tau\mid\tau]$. In the same way, transport
along the composition triangle carries the disk $j[\tau\mid\tau]$
itself to the constant filling, which is $F_{\id}=1$ for the trivial
truncation $\id$ of $\id$.

By Proposition~\ref{prop:fillings}(a), $F_tF_t=F_{t^2}$, where $t^2$
is a truncation of $\tau^2=\id$. The truncations $\id$ and $t^2$ of
$\id$ differ by $t^2\in T$. By Proposition~\ref{prop:fillings}(b),
\[
   S(f,F_t)=F_{t^2}F_{\id}^{-1}=\overline{t^2},
\]
whose index is $\ind(t^2)$. So $\toda{x}=[\ind(t^2)]=I(\B)$ in
$G_1/2G_1\cong\pos/(\pos)^2$, with $I$ as defined in
Section~\ref{sec:halfplane}. In particular $I(\B)$ depends only on
$x$, and $\toda{[\alpha]}=I(\partial\alpha)$.

This $I$ agrees with the half-plane invariant of~\cite{Yang}. Indeed,
a truncation without stabilization, extended by identity ancillas, is
a truncation in our sense with the same index of its square, and the
construction in Lemma~\ref{lem:trunc}, applied at every translate of
the cut, gives truncations with the uniform bounds that the definition
there requires. For the chiral $\Z_3$ QCA, $I(\partial\alpha)$ is
therefore the class of $3$ computed there, which is not a square. If
$\Qspec$ were split, so would be $\Sigma^3\Qspec$, and every bracket in
it would vanish. Hence $\Qspec$ is not split.
\end{proof}

\topic{The ambiguity}
By Lemma~\ref{lem:trunc}, every truncation of $\tau$ is $t\gamma$ with
$\gamma\in T$. By Proposition~\ref{prop:fillings}(b) and centrality,
\[
  F_{t\gamma}F_{t\gamma}=F_t\,\bar\gamma\,F_t\,\bar\gamma
  =F_tF_t\,\bar\gamma^{\,2} .
\]
By the proof of the Main Theorem, $F_{t'}F_{t'}=\overline{t'^2}$ for
every truncation $t'$ of $\tau$. Hence
$\ind((t\gamma)^2)=\ind(t^2)\ind(\gamma)^2$. In particular
$[\ind(t^2)]$ does not depend on $t$, as claimed in
Section~\ref{sec:halfplane}. Since $\gamma\mapsto\bar\gamma$ is onto,
$\bar\gamma^{\,2}$ runs through all squares in $G_1$, so the classes
$\overline{t'^2}$ over all truncations $t'$ fill the whole coset
$\toda{x}$.

\begin{prop}[What the bracket measures]\label{prop:measures}
Let $x=[\B]\in G_3$. Then $\toda{x}=0$ exactly when the Brauer swap of
$\B$ has a truncation $t$ with
$t^2\in N$, that is, such that $t^2$ becomes, after stabilization, a
circuit with gates in a strip along the cut.
\end{prop}

\begin{proof}
If $t^2\in N$, then $\ind(t^2)=1$ by~\eqref{eq:stripab}, so
$\toda{x}=0$ by the Main Theorem. Conversely, suppose $\toda{x}=0$ and
let $t$ be a truncation of $\tau$. Then $\ind(t^2)=\lambda^2$ for some
$\lambda\in\pos$. By~\eqref{eq:stripab} there is $\gamma\in T$ with
$\ind(\gamma)=\lambda^{-1}$. The truncation $t\gamma$ then satisfies
$\ind((t\gamma)^2)=\ind(t^2)\ind(\gamma)^2=1$ by the formula above, so
$(t\gamma)^2\in N$ by~\eqref{eq:stripab}.
\end{proof}

Every strip QCA is a planar circuit after stabilization, since
$G_2=0$. So the gates must lie in a strip for this to have content.
For the chiral $\Z_3$ QCA the bracket is the class of $3$, so no
truncation of the Brauer swap of its boundary algebra squares to an
element of $N$.

\begin{remark}
The proof of the Main Theorem uses $d=2$ only through $G_2=0$, the
index and its last paragraph. Let $d\geq2$ and let $\B$ be a $d$-dimensional invertible
subalgebra. Proposition~\ref{prop:swap-action} holds in $\Z^d$ with the
same proof, so $[\B]\eta\in\pi_1\Qspace_{d+1}=G_d$ is the class of the
Brauer swap $\tau$. If it vanishes, then $\tau\in C$, and the rest of
the proof shows that $\toda{[\B]}$ is the class of $\overline{t^2}$ in
$G_{d-1}/2G_{d-1}$ for every truncation $t$ of $\tau$.
\end{remark}

\subsection{The \texorpdfstring{$k$}{k}-invariant and the action of the Brauer swap}\label{subsec:further}

Let $P$ be the spectrum obtained from the connective cover of
$\Sigma^3\Qspec$ by discarding the homotopy groups above degree two.
It is $\Sigma^3$ of the part of $\Qspec$ in degrees $-3$ to $-1$. Its
only nonzero homotopy groups are $G_3$ in degree zero and $G_1$ in
degree two. They are glued by the $k$-invariant $k$, the last map in
the fiber sequence
\begin{equation}\label{eq:postnikov}
   \Sigma^2HG_1\longrightarrow P\longrightarrow HG_3
   \xrightarrow{\ k\ }\Sigma^3HG_1 .
\end{equation}
For an abelian group $M$ and $x\in M$, let $\widehat x\colon H\Z\to HM$
be the map with $1\mapsto x$ on $\pi_0$.

\begin{result}\label{thm:full}
Evaluation on the maps $\widehat x$ is an isomorphism
\[
  [HG_3,\Sigma^3HG_1]\xrightarrow{\ \cong\ }
     \Hom(G_3,G_1/2G_1),\qquad
  \psi\longmapsto\bigl(x\mapsto \psi\circ\widehat x\bigr),
\]
where $[H\Z,\Sigma^3HG_1]$ is identified with $G_1/2G_1$ by
Lemma~\ref{lem:operations}. It sends $k$ to $x\mapsto\toda{x}$. So,
through the index, the $k$-invariant is the half-plane invariant $I$.
\end{result}

\begin{result}\label{thm:swap}
Let $x=[\B]\in G_3$, and let $a_x$ be the class of the based map of
the action of $C_2$ on $\A\otimes\A$ by the Brauer swap,
\[
   a_x\in[BC_2,\Qspace_3]_*=\widetilde{\Qspec}^3(BC_2)
   =[\Sigma^\infty BC_2,\Sigma^3\Qspec].
\]
Every map of spectra $\phi$ from $\Sigma^3\Qspec$ to a product of
shifted Eilenberg--Mac Lane spectra satisfies $\phi\circ a_x=0$. If
$\B$ is the boundary algebra of the chiral $\Z_3$ QCA, then
$a_x\neq0$.
\end{result}

\topic{The cone of $\eta$}
Let $C_\eta=\Sph\cup_\eta \mathrm{Cone}(\Sigma\Sph)$ be the cofiber of
$\eta\colon\Sigma\Sph\to\Sph$, with collapse map
$p_\eta\colon C_\eta\to\Sigma^2\Sph$. For a spectrum $E$ and
$x\colon\Sph\to E$, an extension $\xi\colon C_\eta\to E$ of $x$ is
the same as a nullhomotopy of $x\eta$. We represent $\eta$ by $\sigma$
on the circle $[\tau]$, so such an extension is a filling of the loop
of $x\sigma$ in $E_0$.

We define $\widetilde2\colon\Sigma^2\Sph\to C_\eta$. Write
$\Sigma^2\Sph$ as two cones on $\Sigma\Sph$ glued along their base.
Map the upper cone to $\mathrm{Cone}(\Sigma\Sph)$ by the cone on the degree two map,
and the lower cone to $\Sph$ by the nullhomotopy of $\eta\circ2$ that
$\sigma$ gives on $\Sigma^\infty\mathbb RP^2$, the cofiber of $2$. On
the common base both are $\eta\circ2$. Collapsing $\Sph$ shows
$p_\eta\widetilde2=2$. If $\xi$ extends $x$ by a filling $F$, then
$\xi\widetilde2$ consists of two copies of $F$, from the cone on the
degree two map, and of $x\sigma$ on the two-cell of $\mathbb RP^2$. So
$\xi\widetilde2$ is $S(x\sigma,F)$, and
\begin{equation}\label{eq:cone}
   \xi\,\widetilde2\in\toda{x}.
\end{equation}

\begin{lemma}\label{lem:operations}
Let $M$ and $V$ be abelian groups with $V$ torsion-free.
\begin{enumerate}
\item[(i)] There is a CW model of $H\Z$ with one cell in each of the
dimensions $0$, $2$ and $3$ and all other cells of dimension at least
four. Its two-skeleton is $C_\eta$, and its three-skeleton
$H\Z^{(3)}$ is $C_\eta$ with a three-cell attached along $\widetilde2$.
\item[(ii)] $[H\Z,\Sigma^2HV]=0$, and restriction to $H\Z^{(3)}$ is an
isomorphism $[H\Z,\Sigma^3HV]\cong[H\Z^{(3)},\Sigma^3HV]$. Composing the
collapse $p_3\colon H\Z^{(3)}\to\Sigma^3\Sph$ with
$v\in V=\pi_3\Sigma^3HV$ induces $V/2V\cong[H\Z^{(3)},\Sigma^3HV]$.
\item[(iii)] Evaluation on the maps $\widehat x$, $x\in M$, gives an
isomorphism $[HM,\Sigma^3HV]\cong\Hom(M,V/2V)$.
\end{enumerate}
\end{lemma}

\begin{proof}
(i) We have $\pi_0C_\eta=\Z$ and $\pi_1C_\eta=\pi_1\Sph/\eta=0$. In
the exact sequence
\[
 \pi_1\Sph\xrightarrow{\ \eta\ }\pi_2\Sph\longrightarrow
 \pi_2C_\eta\xrightarrow{\ (p_\eta)_*\ }\pi_2\Sigma^2\Sph=\Z
 \xrightarrow{\ \eta\ }\pi_1\Sph ,
\]
the first map is onto because $\eta^2$ generates
$\pi_2\Sph$~\cite{Toda}, and the last map has kernel $2\Z$. So
$(p_\eta)_*$ identifies $\pi_2C_\eta$ with $2\Z$, and $\widetilde2$
generates it. Attaching a three-cell along $\widetilde2$ kills $\pi_2$.
Killing the higher homotopy groups in increasing order uses cells of
dimension at least four.

(ii) In the cellular chain complex the differential from degree three
to degree two is multiplication by the degree of $p_\eta\widetilde2$,
which is two. It is injective, so the differential from degree four is
zero. Hence $H^2(H\Z;V)=\ker(2\colon V\to V)=0$, and $H^3(H\Z;V)$ and
$H^3(H\Z^{(3)};V)$ both equal $V/2V$, the cokernel of multiplication by
two on the cochains of the three-cell.

(iii) Choose a free resolution $0\to U_1\to U_0\to M\to0$. It gives a
cofiber sequence $HU_1\to HU_0\to HM$, in which each $HU_i$ is a wedge
of copies of $H\Z$. Since $[HU_1,\Sigma^2HV]=0$ by~(ii), the exact
sequence of maps into $\Sigma^3HV$ reads
\[
 0\longrightarrow[HM,\Sigma^3HV]\longrightarrow
 \Hom(U_0,V/2V)\longrightarrow\Hom(U_1,V/2V).
\]
Its kernel is $\Hom(M,V/2V)$. Lifting $x\in M$ to $U_0$ shows that the
resulting homomorphism is evaluation on $\widehat x$.
\end{proof}

\begin{proof}[Proof of Theorem~\ref{thm:full}]
Since $G_1\cong\pos$ is free abelian on the primes,
Lemma~\ref{lem:operations}(iii) gives the isomorphism. Fix $x\in G_3$.
The connective cover of $\Sigma^3\Qspec$ is $K(\Z^2)$, and its $\pi_1$
is $G_2=0$. So $x$ extends to $\xi\colon C_\eta\to K(\Z^2)$, and
$z=\xi\widetilde2$ lies in $\toda{x}$ by~\eqref{eq:cone}. Let
$\rho\colon K(\Z^2)\to P$ be the projection. It is an isomorphism on
$\pi_2$, and so is the map $\Sigma^2HG_1\to P$. Let
$b\colon\Sigma^2\Sph\to\Sigma^2HG_1$ correspond to $z$. Then the left
square below commutes, and we complete it to a map of cofiber
sequences, with~\eqref{eq:postnikov} as the bottom row.
\[
\begin{array}{ccccccc}
 \Sigma^2\Sph &\xrightarrow{\ \widetilde{2}\ }& C_\eta
  &\longrightarrow& H\Z^{(3)} &\xrightarrow{\ p_3\ }& \Sigma^3\Sph\\[2pt]
 \big\downarrow\scriptstyle \zeta && \big\downarrow\scriptstyle \rho\xi &&
 \big\downarrow\scriptstyle e && \big\downarrow\scriptstyle\Sigma\zeta\\[2pt]
 \Sigma^2HG_1 &\longrightarrow& P &\longrightarrow& HG_3
   &\xrightarrow{\ k\ }& \Sigma^3HG_1
\end{array}
\]
The map $e$ sends $1$ to $x$ on $\pi_0$. A map from the connective
spectrum $H\Z^{(3)}$ to $HG_3$ is determined by its effect on $\pi_0$,
so $e$ is the restriction of $\widehat x$ to $H\Z^{(3)}$. The right
square gives $(k\widehat x)|_{H\Z^{(3)}}=(\Sigma\zeta)\,p_3$, up to a sign
from the conventions for cofiber sequences, which does not matter
modulo two. By Lemma~\ref{lem:operations}(ii), $k\widehat x$
corresponds to the class of $z$ modulo $2G_1$, which is $\toda{x}$. By
the Main Theorem, its index is $I(\B)$ for $x=[\B]$.
\end{proof}

\begin{proof}[Proof of Theorem~\ref{thm:swap}]
The based map $BC_2\to\Qspace_3$ is $j|_{BC_2}$, so $a_x=x\sigma$ by
Proposition~\ref{prop:swap-action}, and $\phi a_x=0$ by
Section~\ref{subsec:toda}. Now let $\B$ be the boundary algebra of the
chiral $\Z_3$ QCA. If $a_x$ were zero, its restriction to
$\mathbb RP^2$ would be null, and $\toda{x}$ would vanish by
Lemma~\ref{lem:rp2}. But $\toda{x}$ is the class of $3$ by the Main
Theorem. So $a_x\neq0$.
\end{proof}

\begin{remark}
The class $a_x$ is nonetheless detected by a map of spaces. The base
point component of $\Qspace_3$ is simply connected, since $G_2=0$, so
its second Postnikov section is $K(G_1,2)$. Let $p$ be the projection.
Then $p\circ a_x$ is the class $\toda{x}$ in
$H^2(BC_2;G_1)=G_1/2G_1$. Indeed, restriction to $\mathbb RP^2$ is an
isomorphism on $H^2$, since the cellular boundary of the three-cell of
$\mathbb RP^\infty$ is zero, and after the loop on the one-skeleton is
contracted, the value on the two-cell is the sphere $S(x\sigma,F)$ of
Lemma~\ref{lem:rp2}. So the projection to $K(G_1,2)$ detects the action
of the Brauer swap, although every map of spectra from $\Sigma^3\Qspec$
to a split spectrum kills $a_x$.
\end{remark}
\clearpage
\renewcommand{\bibliofont}{\small\raggedright}

\end{document}